\documentclass[a4paper,fleqn]{cas-sc}
\usepackage[numbers]{natbib}
\usepackage{hyperref}
\usepackage{wrapfig}
\usepackage{graphicx}
\usepackage{subcaption}
\usepackage{cleveref}
\usepackage{lineno}
\usepackage{float}
\usepackage{doi}

\def\tsc#1{\csdef{#1}{\textsc{\lowercase{#1}}\xspace}}
\tsc{WGM}
\tsc{QE}
\tsc{EP}
\tsc{PMS}
\tsc{BEC}
\tsc{DE}

\begin{document}
\let\WriteBookmarks\relax
\def\floatpagepagefraction{1}
\def\textpagefraction{.001}
\shorttitle{Operation and performance of the ALICE Muon IDentifier RPCs during LHC Run 3}
\shortauthors{L. Quaglia et~al.}

\title [mode = title]{Operation and performance of the ALICE Muon IDentifier RPCs during LHC Run 3}                      




\author[1,2,3]{L. Quaglia}[type=editor,
                        auid=000,bioid=1,
                        orcid=0000-0002-0793-8275]
\cormark[1]
\ead{l.quaglia@unito.it}

\author[]{on behalf of the ALICE collaboration}


\affiliation[1]{organization={Università degli Studi di Torino, Dipartimento di Fisica},
                addressline={via Pietro Giuria 1}, 
                city={Torino},
                postcode={10125}, 
                state={Torino},
                country={Italy}}

\affiliation[2]{organization={Istituto Nazionale di Fisica Nuclere, sezione di Torino},
                addressline={via Pietro Giuria 1}, 
                city={Torino},
                postcode={10125}, 
                state={Torino},
                country={Italy}}

\affiliation[3]{organization={Institute for Power Systems and High Voltage Technology, ETH Zurich},
                addressline={Physikstrasse 3}, 
                city={Zurich},
                postcode={8092},  
                country={Switzerland}}

\cortext[cor1]{Corresponding author}


\begin{abstract}
ALICE (A Large Ion Collider Experiment) is a multi-purpose detector installed at the CERN Large Hadron Collider (LHC). Its main goal is the characterization of the quark-gluon plasma (QGP) in ultra-relativistic heavy-ion collisions. The QGP is a state of nuclear matter where quarks and gluons are not confined into hadrons. In the forward rapidity region (2.5 < y < 4) ALICE is equipped with a muon spectrometer (MS), allowing the study of the muonic decays of quarkonia (bound states of c$\bar{\mathrm{c}}$ and b$\bar{\mathrm{b}}$ quarks) and open heavy-flavor particles, both key probes to investigate QGP properties.

During the LHC Run 1 and Run 2, event selection in the MS was based on a hardware trigger provided by a set of 72 Resistive Plate Chambers (RPCs) operated in maxi-avalanche mode and referred to as Muon Trigger (MTR). Following a successful upgrade during the LHC Long Shutdown 2 (2019-2022), ALICE is now taking data in continuous readout mode without a hardware trigger and the Muon Trigger has evolved into a Muon Identifier (MID).

To cope with increased luminosities, prevent aging and enable triggerless readout mode, two major upgrades were carried out. The front-end electronics now include a pre-amplification stage, allowing low-gain (avalanche) operation with lower threshold and high voltage, while the back-end electronics were adapted for continuous readout. These upgrades allow the detector to operate safely and without dead time at a hadronic interaction rate of 50 kHz in Pb-Pb collisions, an increase by more than a factor 5 with respect to Run 2.

A summary of the MID operation during the whole LHC Run 3 will be presented in the contribution. This includes an overview of the RPC performance in terms of efficiency, dark current, dark counting rate and data quality, as well as a report on the charge integrated during Run 3 and a comparison with the Run 1 and Run 2 trends.
\end{abstract}


\maketitle

\section{Introduction}
\label{sec:intro}
A Large Ion Collider Experiment (ALICE) \cite{ALICE} is one of the four large experiments located at the Large Hadron Collider (LHC) at the CERN laboratory in Geneva, Switzerland. ALICE is a multi-purpose particle detector, designed for data taking across different colliding systems (e.g. proton-proton or heavy-ion collisions), but it is mainly focused on the study of quark-gluon-plasma (QGP) \cite{QGP} in heavy-ion collisions. QGP is a  state of nuclear matter where quarks and gluons are not confined into hadrons. The data collected in proton-proton (pp) collisions serves as a baseline to evaluate the effects of QGP formation.

The ALICE detector is divided into two distinct detection regions: the central barrel ($\mid \eta \mid$ < 0.9), and the Muon Spectrometer (MS, -4 < $\eta$ < -2.5). The detectors in the central barrel provide charged particle identification, tracking and detection. The muons originating from the decays of particles produced in the collisions are tracked and identified by the MS. The latter is composed by two tracking detectors (Muon Forward Tracker (MFT) \cite{MFT} and Muon CHambers (MCH) \cite{mid}), a set of two absorbers (front absorber and iron filter) to reduce the flux of hadrons in the MS, a dipole magnet to bend muon tracks to measure their charge and estimate their momentum and, lastly, two stations of Resistive Plate Chambers (RPCs), placed behind the iron filter \cite{mid}. Until the end of LHC Run 2 (2018), the RPCs were referred to as \textit{Muon TRigger} (MTR), since they provided a hardware trigger to the other detectors in the MS. Starting from 2022, ALICE is running in continuous readout mode (i.e. without any hardware trigger) \cite{o2} and the RPCs are now referred to as \textit{Muon IDentifier} (MID) since they are used to provide offline muon identification and bunch crossing determination.

After 4 years of operation in LHC Run 3 (2022-2026), a comprehensive study of the RPC performance has been carried out and it will be summarized in this contribution. The paper is organized as follows: Section \ref{sec:mid} contains a detailed description of the MID RPCs, Section \ref{sec:perf} is focused on the operations and performance of the MID RPCs during the LHC Run 3 and Section \ref{sec:conc} contains the conclusion and outlook for the upcoming LHC Run 4.

\section{The ALICE Muon IDentifier and its Run 3 upgrades}
\label{sec:mid}

\begin{figure}[]
\centering
    \begin{subfigure}{.4\linewidth}
    \centering
    \includegraphics[width=\linewidth]{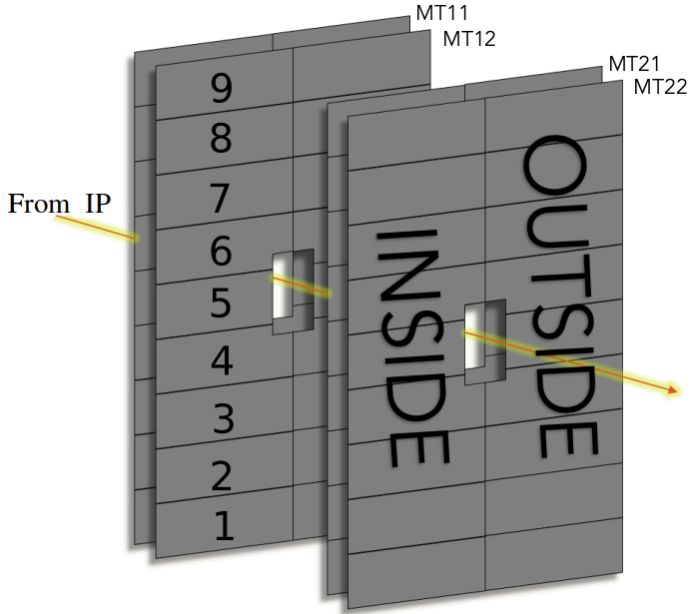}
    \caption{Sketch of the two MID detection stations, each comprising two planes. Each RPC is numbered 1 to 9 (from bottom to top) and each plane is further divided into two half-planes (inside and outside).}
    \label{fig:mid}
  \end{subfigure}
    \hfill
  \begin{subfigure}{.57\linewidth}
    \centering
    \includegraphics[width=\linewidth]{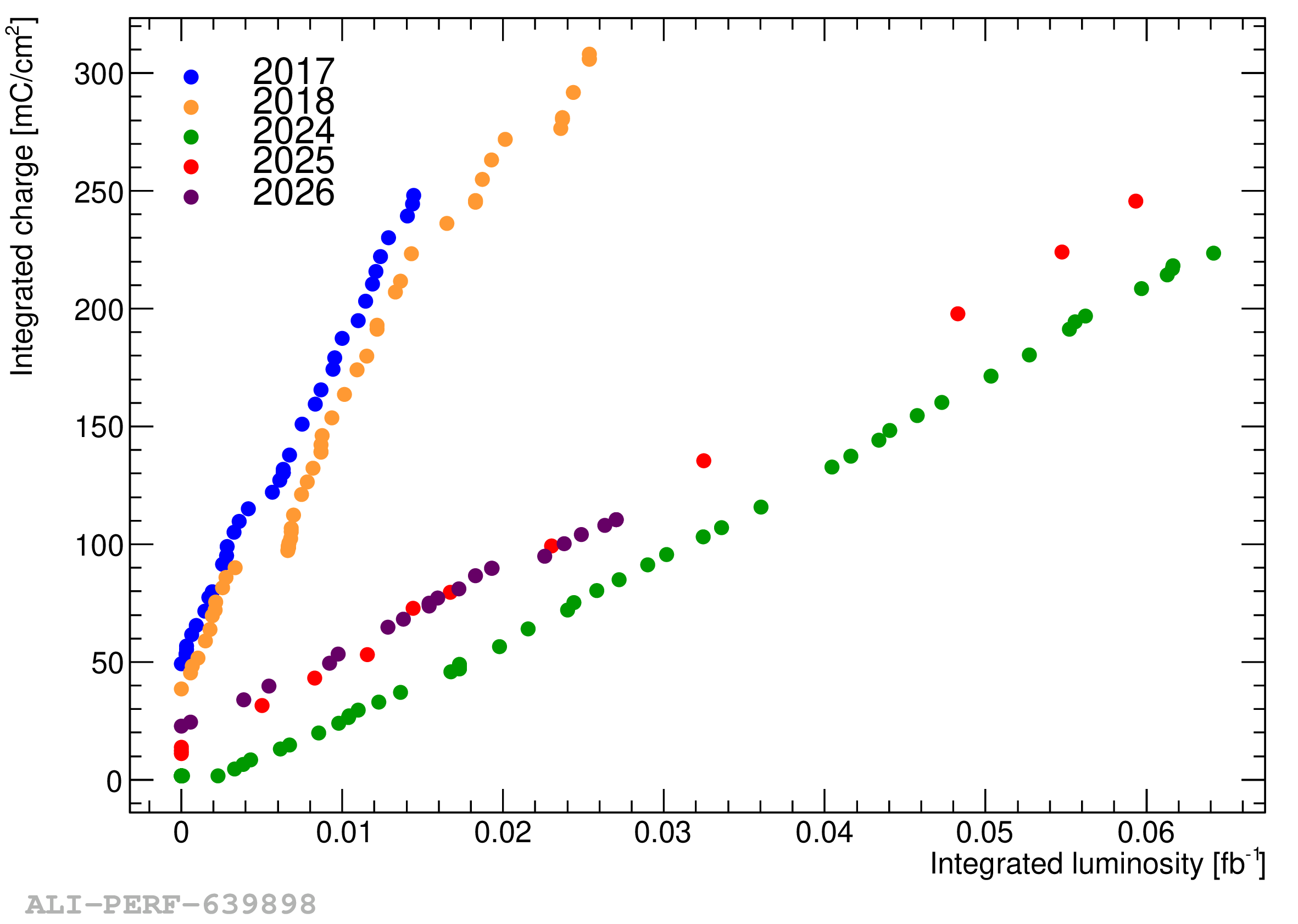}
    \caption{Total integrated charge (summed over all RPCs) as a function of the delivered luminosity in pp collisions. Comparison of Run 2 (2017-18) and Run 3 (2023-26) values.}
    \label{fig:intChargevsLumi}
  \end{subfigure}

\end{figure}

The MID is composed by 72 single gap RPCs, with 2~mm thick Bakelite ($\rho\approx$10$^{9}$-10$^{10}$~$\Omega \cdot$cm) electrodes and a 2~mm gas gap. The RPCs are arranged in two stations (MT1 and MT2) of two detection planes each (MT11, MT12, MT21, and MT22). The two stations are located at 16~m (MT1) and 17~m (MT2) from the interaction point. The total area covered by the RPCs is $\approx$140~m$^{2}$ and the RPCs have different geometry to allow the beam passage, as shown in Figure \ref{fig:mid}. The RPCs are operated with a gas mixture composed of 89.7\%~C$_{2}$H$_{2}$F$_{4}$, 10\%~i-C$_{4}$H$_{10}$ and 0.3\%~SF$_{6}$, with the addition of 37\% relative humidity. 

Signal readout is performed by means of orthogonal copper strips, which provides 2D information on the muon impact point on the RPCs. The horizontal strips are referred to as \textit{bending-plane} (BP) while the vertical ones as \textit{non-bending-plane} (NBP), since the muon tracks are bent vertically by the dipole magnet. As part of the upgrades for Run 3, a new front-end electronic board (FEERIC) \cite{feeric} was installed on the MID RPCs. The new chip is equipped with a pre-amplification stage, enabling operation at lower high voltage working point (WP) and lower electronics threshold ($\approx$190~fC), preventing detector aging and improving rate capability. The effects of this upgrade are visible in Fig. \ref{fig:intChargevsLumi}, where the total integrated charge (summed over all RPCs) is shown as a function of the delivered luminosity in pp collisions. The lowering of the WP thanks to the new FEE, lead to the observed decrease in slope between Run 2 (2017-18) and Run 3 (2023-26). The average WP reduction is $\approx$500~V, effectively transitioning RPC operation from maxi-avalanche to avalanche mode, without any changes to the gas mixture. Moreover, the back-end readout electronics have been upgraded to cope with the triggerless data-taking operations \cite{o2}.

\section{Run 3 operations and performance}
\label{sec:perf}

In this section, the evolution over time of the detection efficiency, dark current/counting rate, and integrated charge will be presented.

\subsection{RPC detection efficiency}
\label{sub:eff}

The RPC detection efficiency is estimated using reconstructed muon tracks and it is defined as the ratio between the number of muon tracks detected by the detection element under study, divided by the total number of reconstructed muon tracks crossing the given detection element. The efficiency can be computed separately on the bending and non-bending plane or for the coincidence of the two. Three levels of granularity are considered: average efficiency per MID detection plane, efficiency per RPC, and efficiency per local board (LB), with the latter reading 8 or 16 strips, depending on its position.

\begin{figure}
\centering
  \begin{subfigure}[t]{.4\linewidth}
    \centering
    \includegraphics[width=\linewidth]{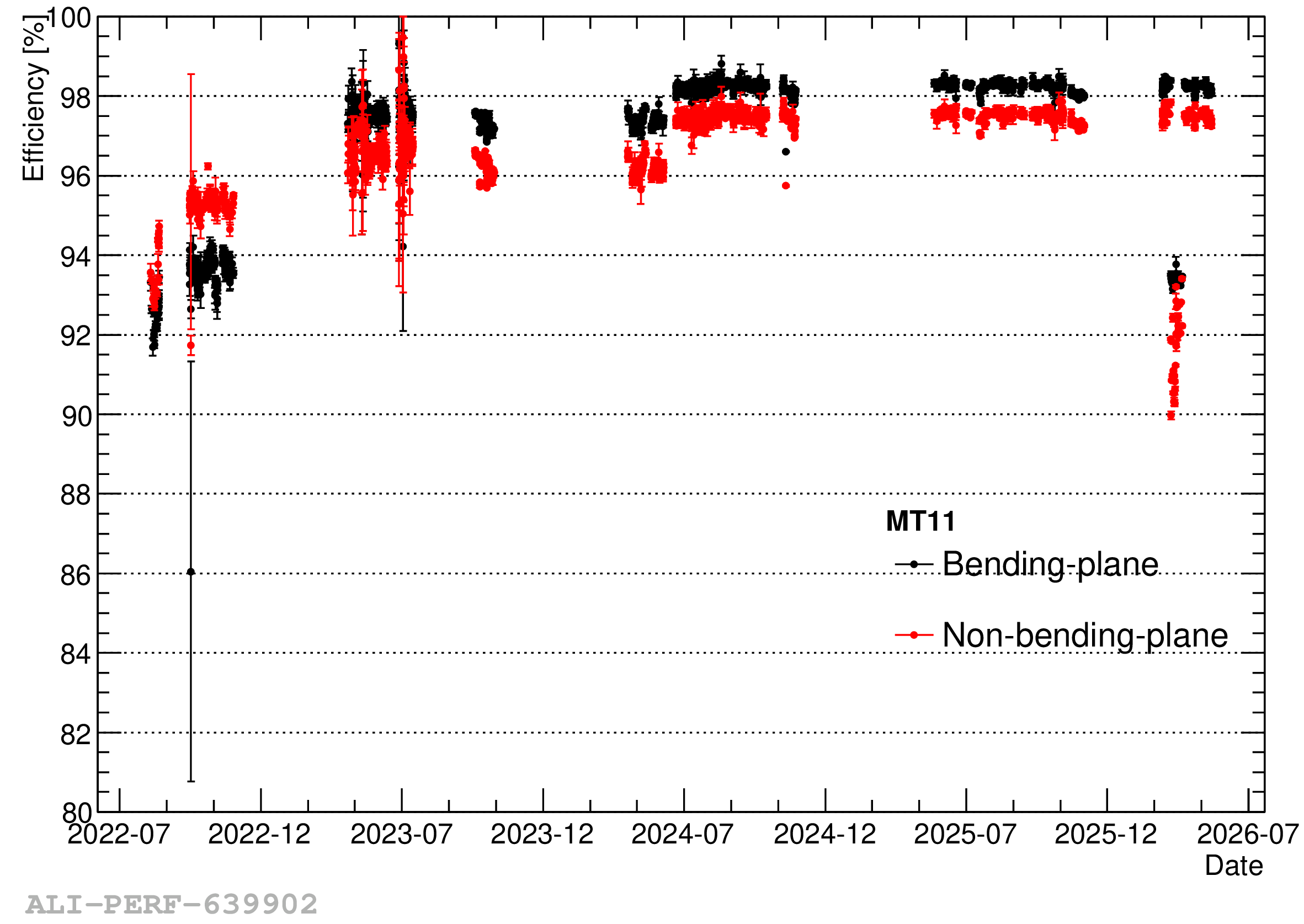}
    \caption{MT11 average efficiency on BP and NBP.}
    \label{fig:eff_MT11}
  \end{subfigure}
  \begin{subfigure}[t]{.4\linewidth}
    \centering
    \includegraphics[width=\linewidth]{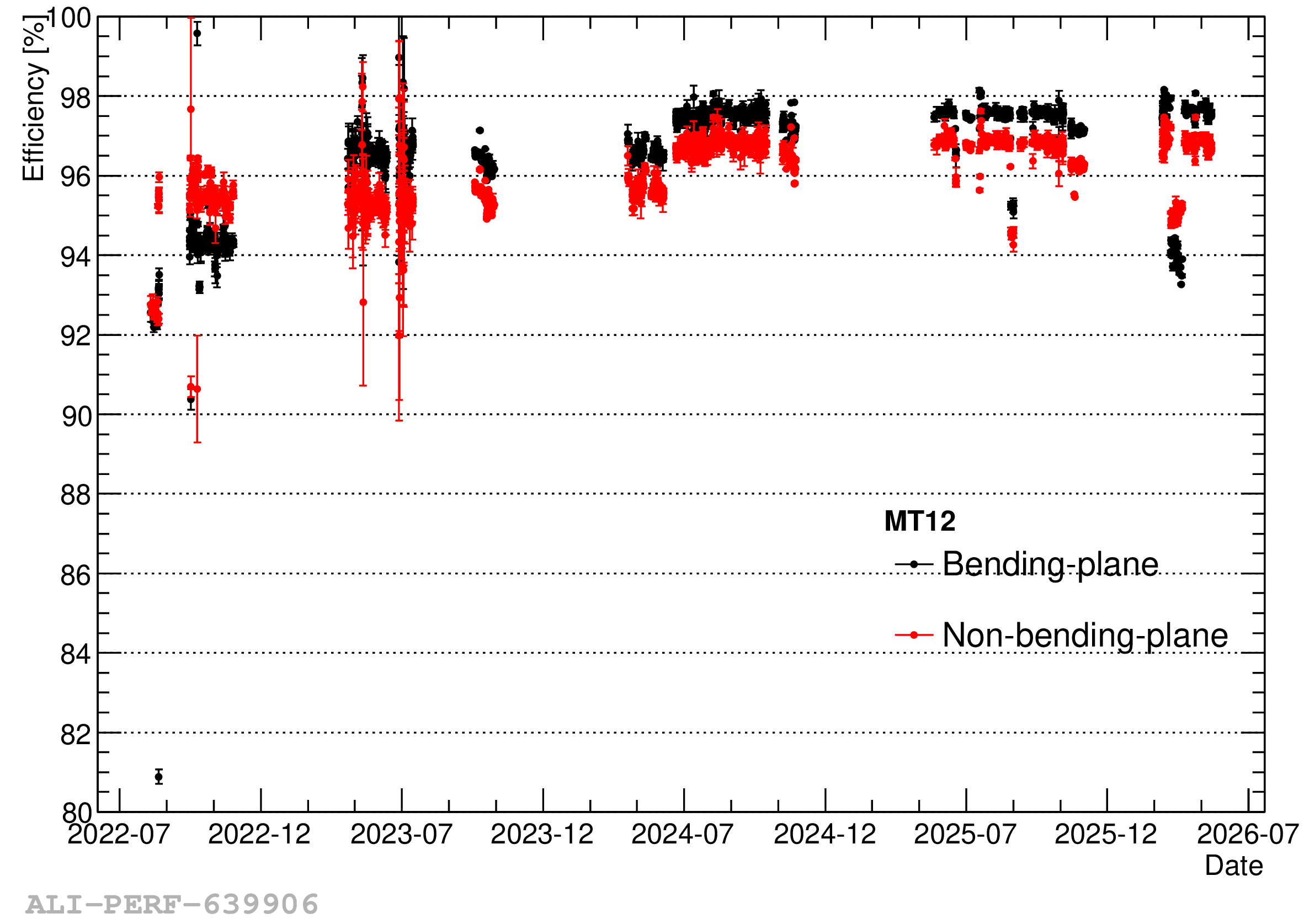}
    \caption{MT12 average efficiency on BP and NBP.}
    \label{fig:eff_MT12}
  \end{subfigure}

  \medskip

  \begin{subfigure}[t]{.4\linewidth}
    \centering
    \includegraphics[width=\linewidth]{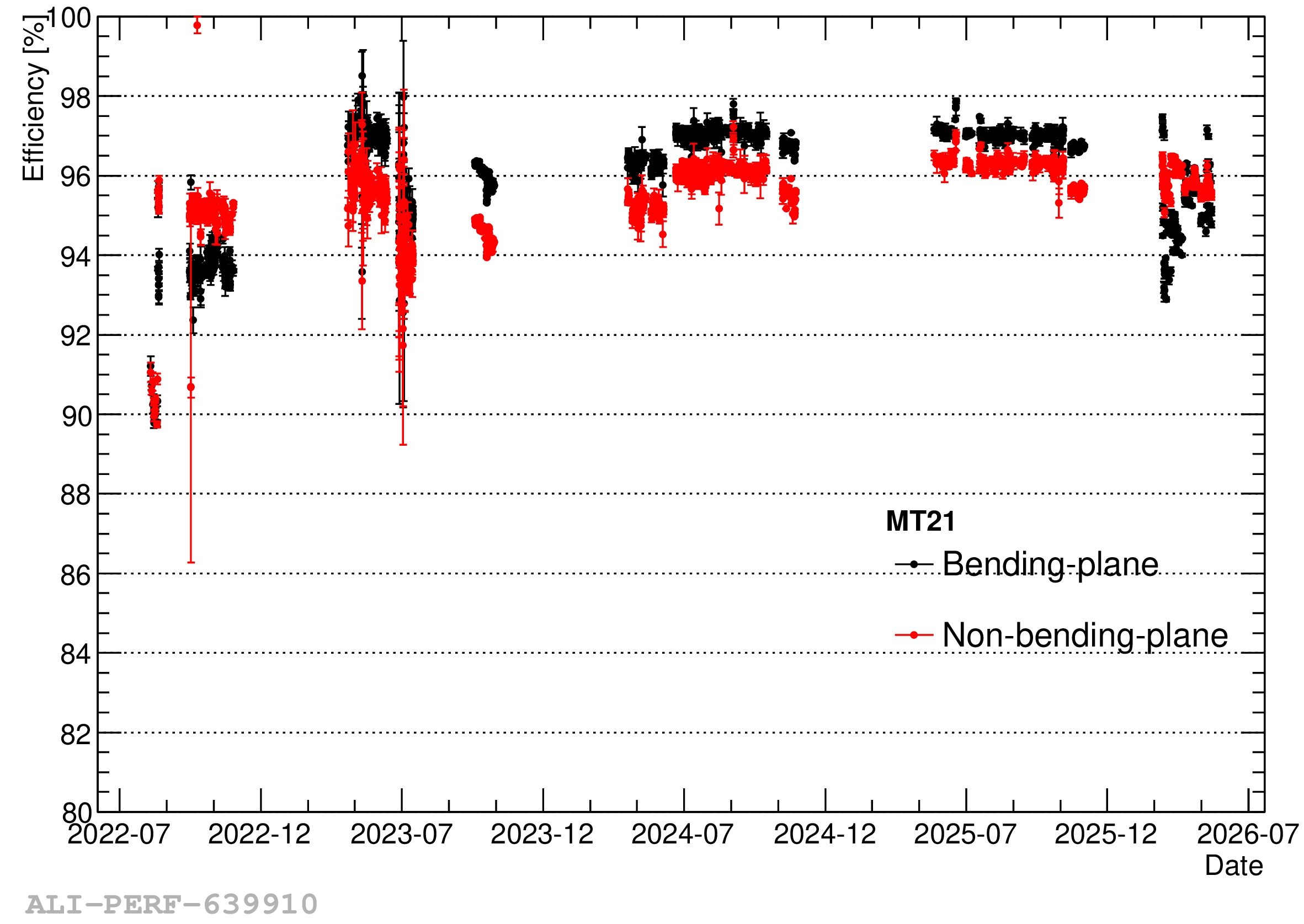}
    \caption{MT21 average efficiency on BP and NBP.}
    \label{fig:eff_MT21}
  \end{subfigure}
  \begin{subfigure}[t]{.4\linewidth}
    \centering
    \includegraphics[width=\linewidth]{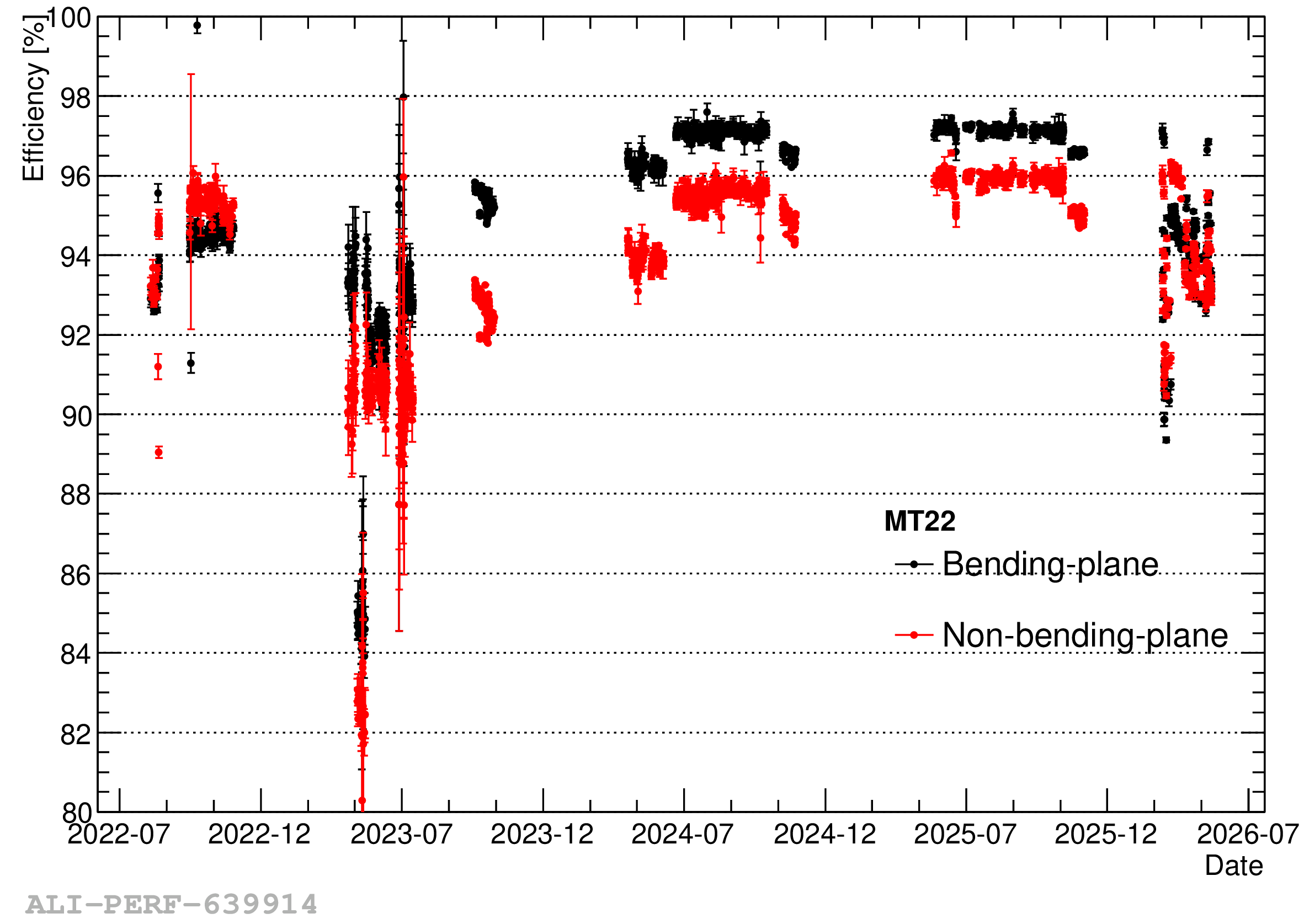}
    \caption{MT22 average efficiency on BP and NBP.}
    \label{fig:eff_MT22}
  \end{subfigure}
  \caption{Black curve: bending-plane strips; red curve: non-bending-plane strips.}
  \label{fig:avgEffPerPlane}
\end{figure}

\Cref{fig:eff_MT11,fig:eff_MT12,fig:eff_MT21,fig:eff_MT22} show the average efficiency for the whole Run 3 for each MID plane. After a fine-tuning of the WP carried out in 2024 \cite{liviaRPC2024}, the efficiency reached values above 96\% across all detection planes and it remained stable in time until the end of Run 3. The decrease observed in MT22 during 2023 is to due to an incorrect threshold polarity set on two RPCs, lowering the average efficiency. Furthermore, the slight efficiency drop seen at the beginning of 2026 is the result of a synchronization issue at the interface between the detector readout and the ALICE data acquisition, hence not an actual RPC issue.

\subsection{Dark counting rate and dark current}
\label{sub:dark}

Dark counting rate is defined as the detector counting rate in absence of collisions in the LHC. The two main contributions to the dark rate are intrinsic electronic noise and detector noise. To monitor the status of the detector, the latter is of greater interest. The dark counting rate can be estimated using what in ALICE is indicated as calibration runs, during which the strip counting rate is measured. Specifically, one calibration run is carried out before the start of every LHC fill, with the high voltage set to $\approx$8~kV (in preparation for the fill) and the other at the end of data-taking when the LHC beams are dumped, with the HV at nominal WP ($\approx$9.7~kV). The calibration before the fill is dominated by electronic noise while the one after the fill by the intrinsic RPC counting rate. 

\begin{figure}
  \centering
    \includegraphics[width=0.6\linewidth]{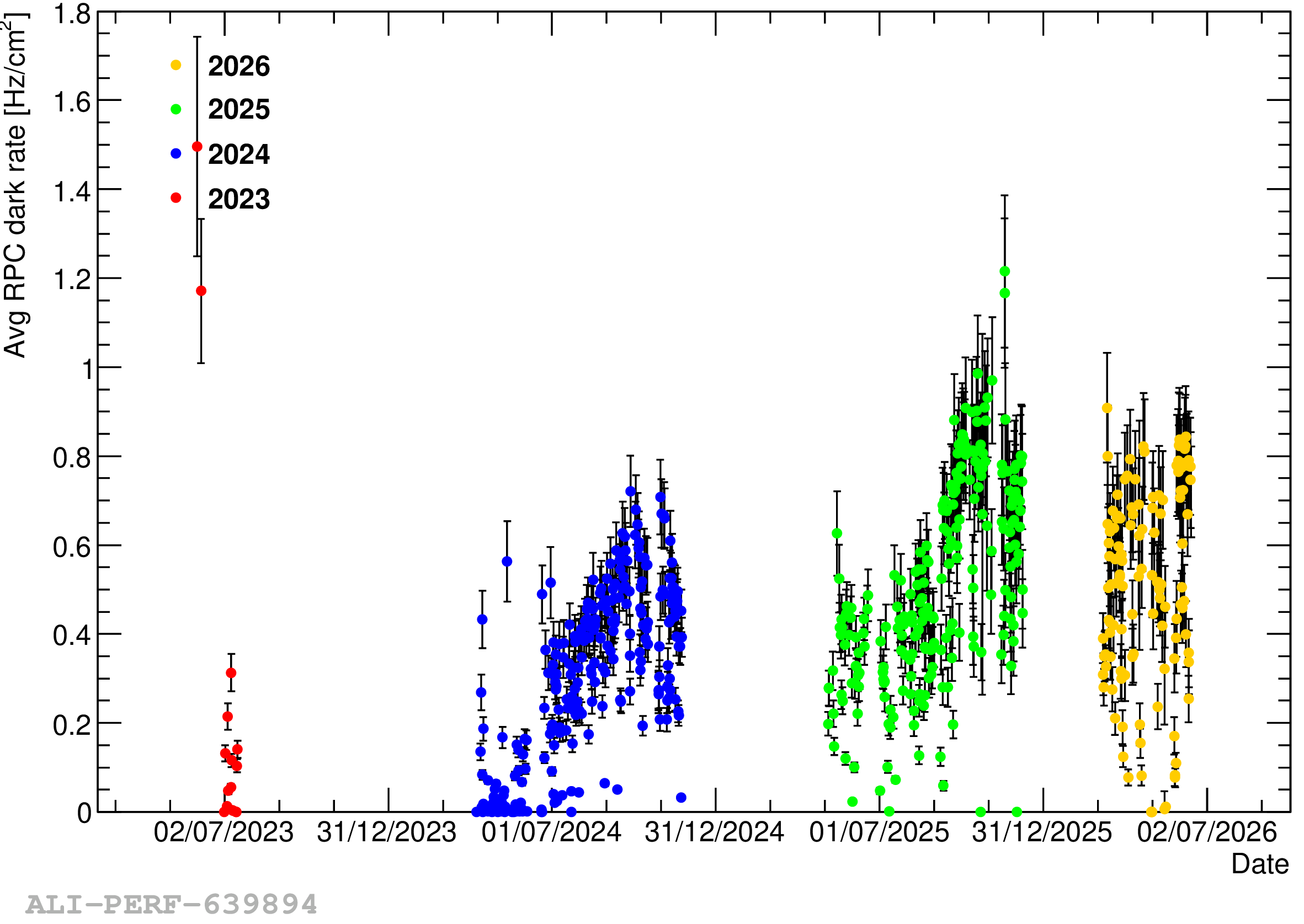} 
    \caption{Average dark counting rate per RPC as a function of time. The reader can refer to the text for more details on how this quantity is calculated.}
    \label{fig:darkRate}
\end{figure}

It is therefore possible to take runs in pairs, before/after each fill, and subtract the electronic noise (measured before the fill) to extract the detector noise. Once this is done, the average noise counting rate per RPC is computed from the single strip rates and a global average is extracted and shown in Fig. \ref{fig:darkRate}. The results refer only to the NBP strips: since the computed rate is not corrected for cluster size effects, the larger average strip size on the NBP provides a better proxy for the noise cluster rate. 
Since the dark counting rate is computed at the end of the fill, it can be affected by residual material activation and this can partly explain the observed run-by-run variability. However, there seems to have been an overall increasing trend between 2023 and 2025, not observed in 2026. It will be important to monitor how this evolves at the beginning of LHC Run 4, after a prolonged shutdown period. In general the measured values are slightly higher than those in Run 1 \cite{perfRun1}. This can be explained by considering the lower electronics threshold mentioned in Section \ref{sec:mid}.

Dark current is defined as the current absorbed by the RPCs when no beams are circulating in the LHC and no collisions are occurring. This current can have several origins, among which electron emission from defects (e.g. sharp tips) on the cathode. It is well known that an increase of absorbed dark current could be an early indication of the appearance of aging effects in the RPCs. For this reason, this quantity has to be closely monitored during RPC operation, using periods of time with no circulating beams and RPCs kept at their nominal working voltage. 

\begin{figure}
\centering
  \begin{subfigure}[t]{.4\linewidth}
    \centering
    \includegraphics[width=\linewidth]{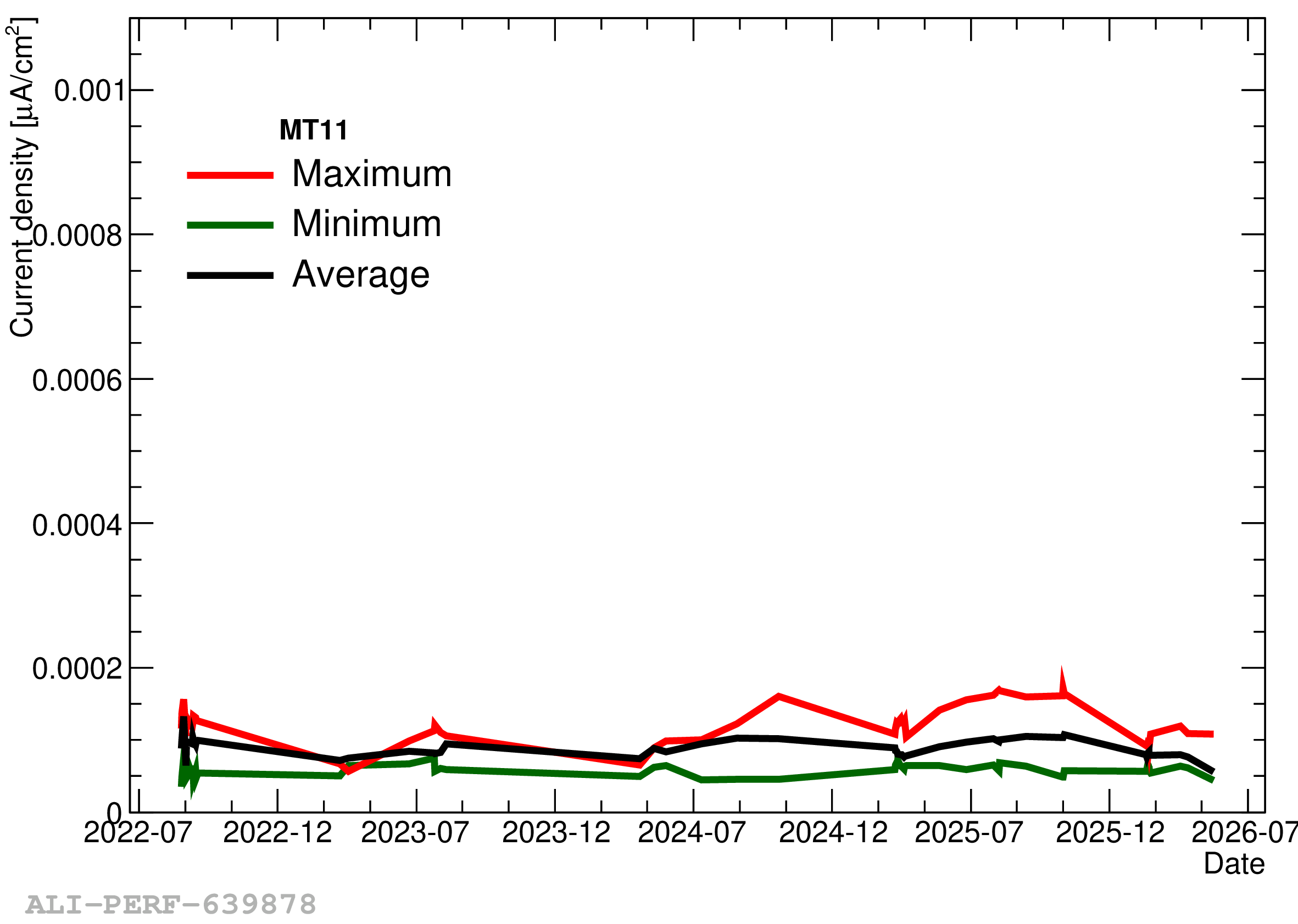}
    \caption{MT11 dark current.}
    \label{fig:darkCurrent_MT11}
  \end{subfigure}
  \begin{subfigure}[t]{.4\linewidth}
    \centering
    \includegraphics[width=\linewidth]{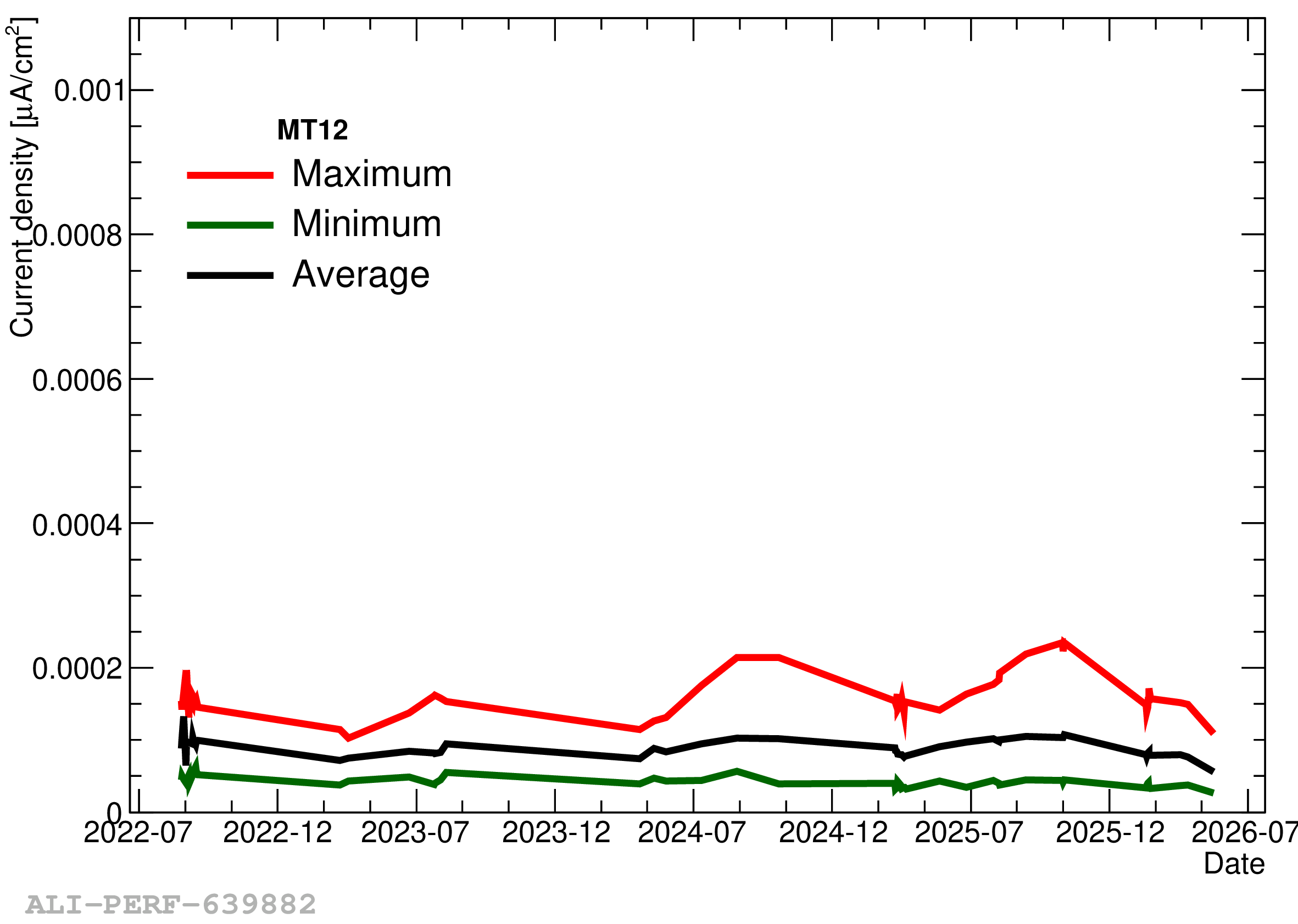}
    \caption{MT12 dark current.}
    \label{fig:darkCurrent_MT12}
  \end{subfigure}

  \medskip

  \begin{subfigure}[t]{.4\linewidth}
    \centering
    \includegraphics[width=\linewidth]{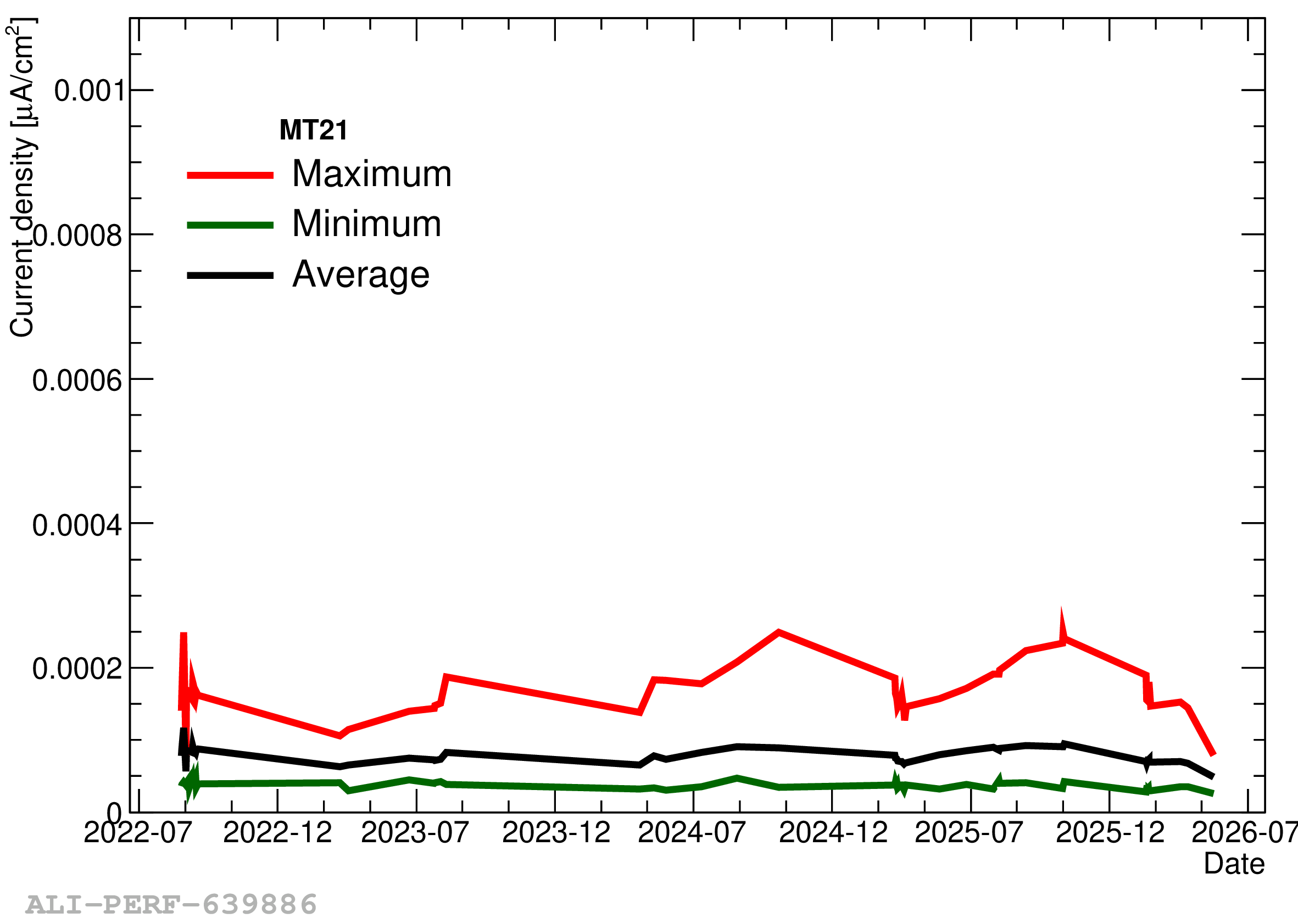}
    \caption{MT21 dark current.}
    \label{fig:darkCurrent_MT21}
  \end{subfigure}
  \begin{subfigure}[t]{.4\linewidth}
    \centering
    \includegraphics[width=\linewidth]{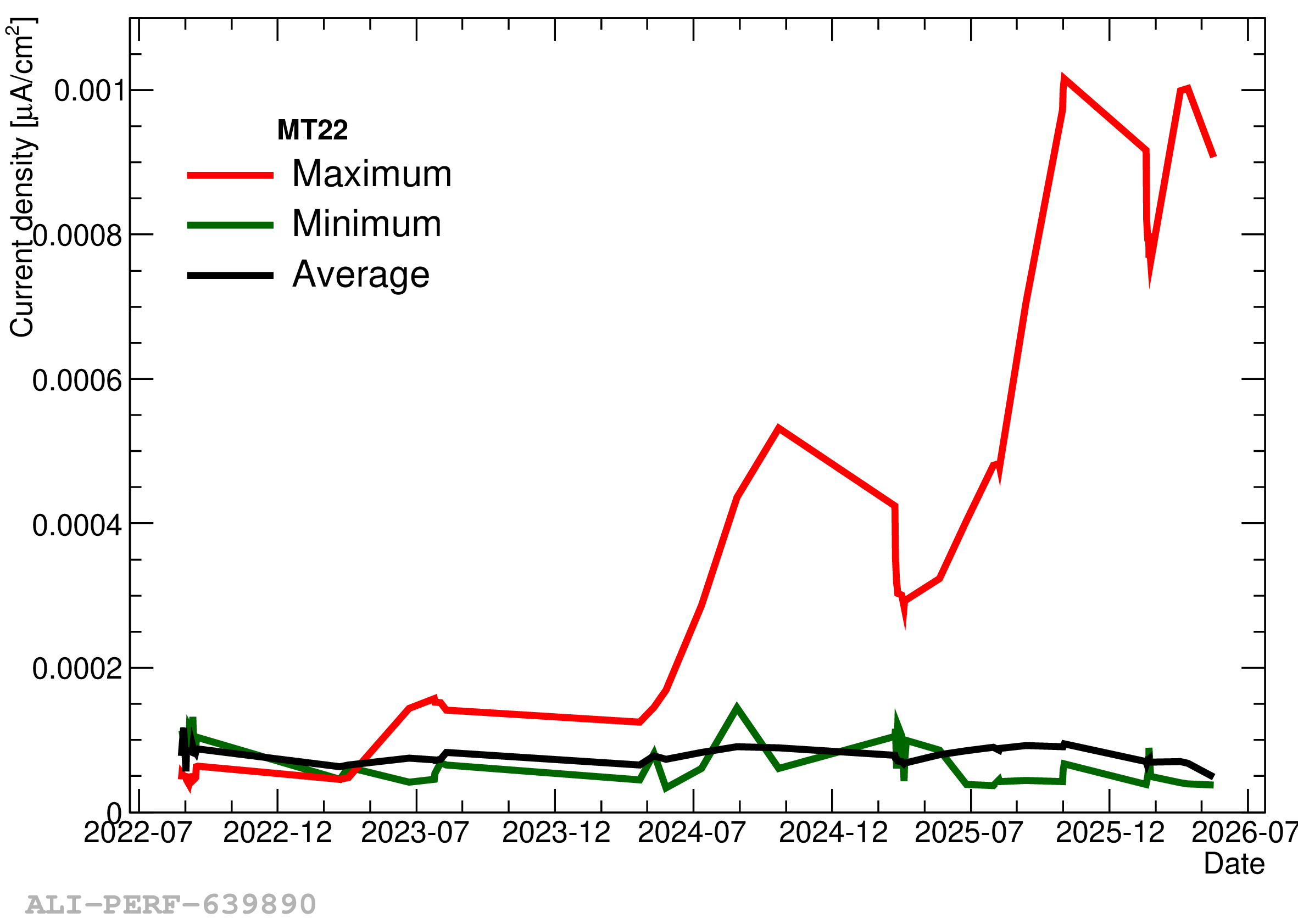}
    \caption{MT22 dark current.}
    \label{fig:darkCurrent_MT22}
  \end{subfigure}
  \caption{RPC dark current as a function of time during LHC Run 3. Black curve: plane average. Green (red) curve: RPC with the lowest (highest) dark current at the end of Run 3.}
  \label{fig:darkCurrent}
\end{figure}

\Cref{fig:darkCurrent_MT11,fig:darkCurrent_MT12,fig:darkCurrent_MT21,fig:darkCurrent_MT22} shows the trend of the absorbed dark current for each MID plane. In each subplot, the black curve represents the average of the MID plane, the green (red) curve refers to the RPC with the lowest (highest) dark current at the end of Run 3. The dark current is rather stable throughout the whole analysed period and is generally below 0.0001~$\mu \text{A}/\text{cm}^{2}$, with values similar to Run 1 and 2. The only clear outlier on the MT22 plane is an RPC which shows an increasing trend between 2022 and 2026. This is a single problematic detector, which is already being closely monitored. Despite this observation, no performance degradation (i.e. efficiency decrease or increase in dark counting rate) has been observed so far in this specific RPC.

\subsection{Integrated charge}
\label{sub:intcharge}

\begin{figure}
\centering
  \begin{subfigure}[t]{.4\linewidth}
    \centering
    \includegraphics[width=\linewidth]{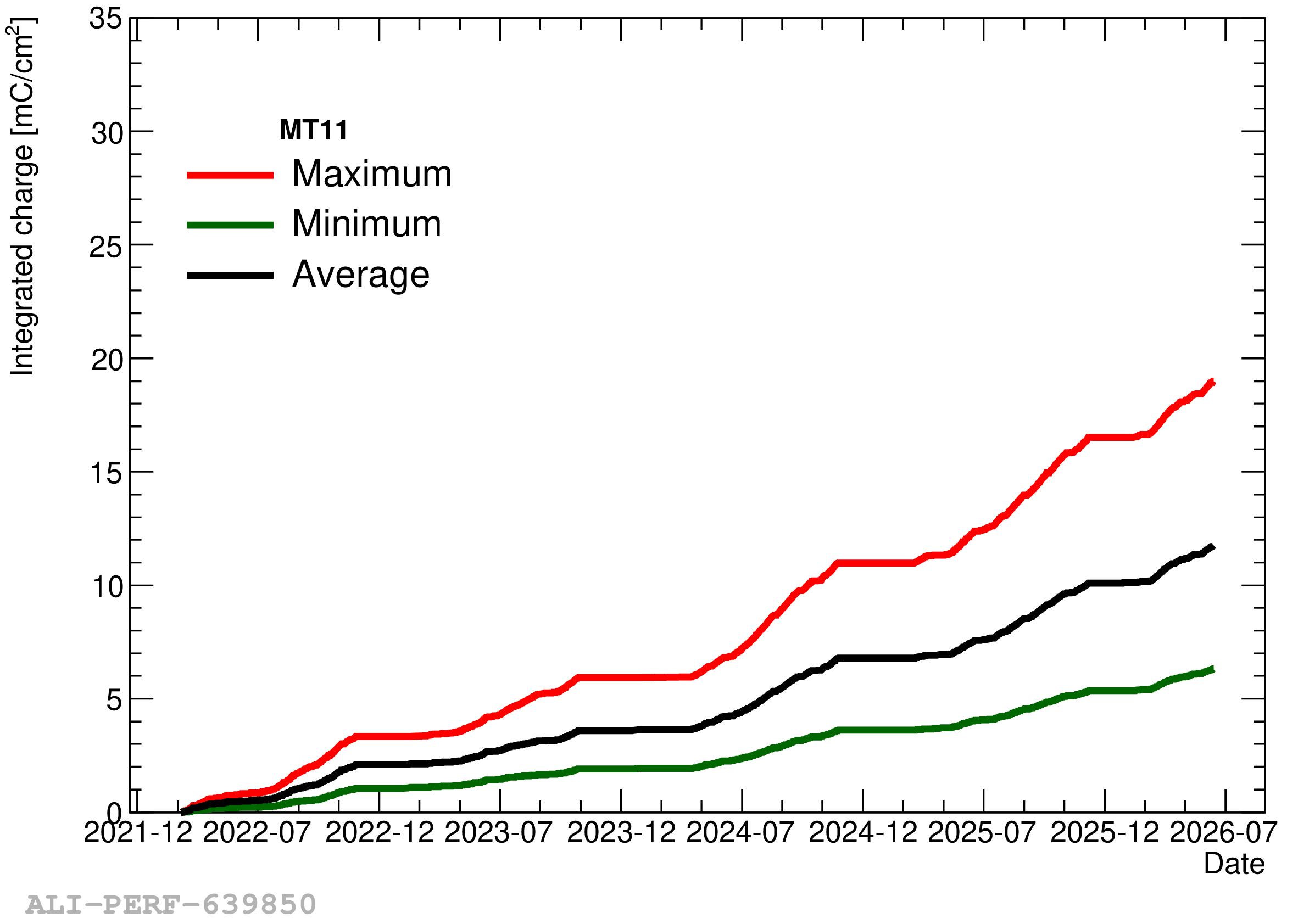}
    \caption{MT11 integrated charge.}
    \label{fig:intCharge_MT11}
  \end{subfigure}
  \begin{subfigure}[t]{.4\linewidth}
    \centering
    \includegraphics[width=\linewidth]{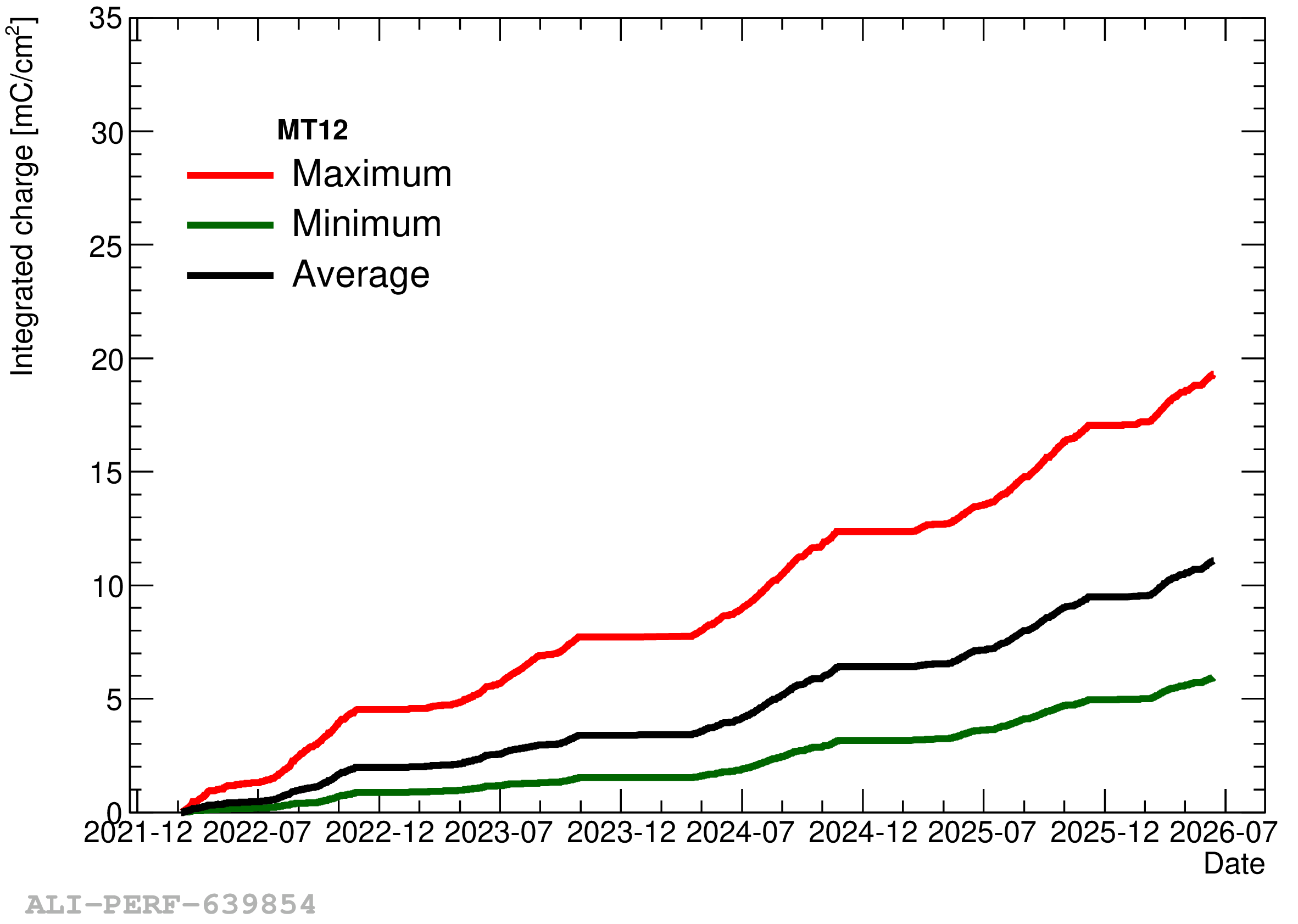}
    \caption{MT12 integrated charge.}
    \label{fig:intCharge_MT12}
  \end{subfigure}

  \medskip

  \begin{subfigure}[t]{.4\linewidth}
    \centering
    \includegraphics[width=\linewidth]{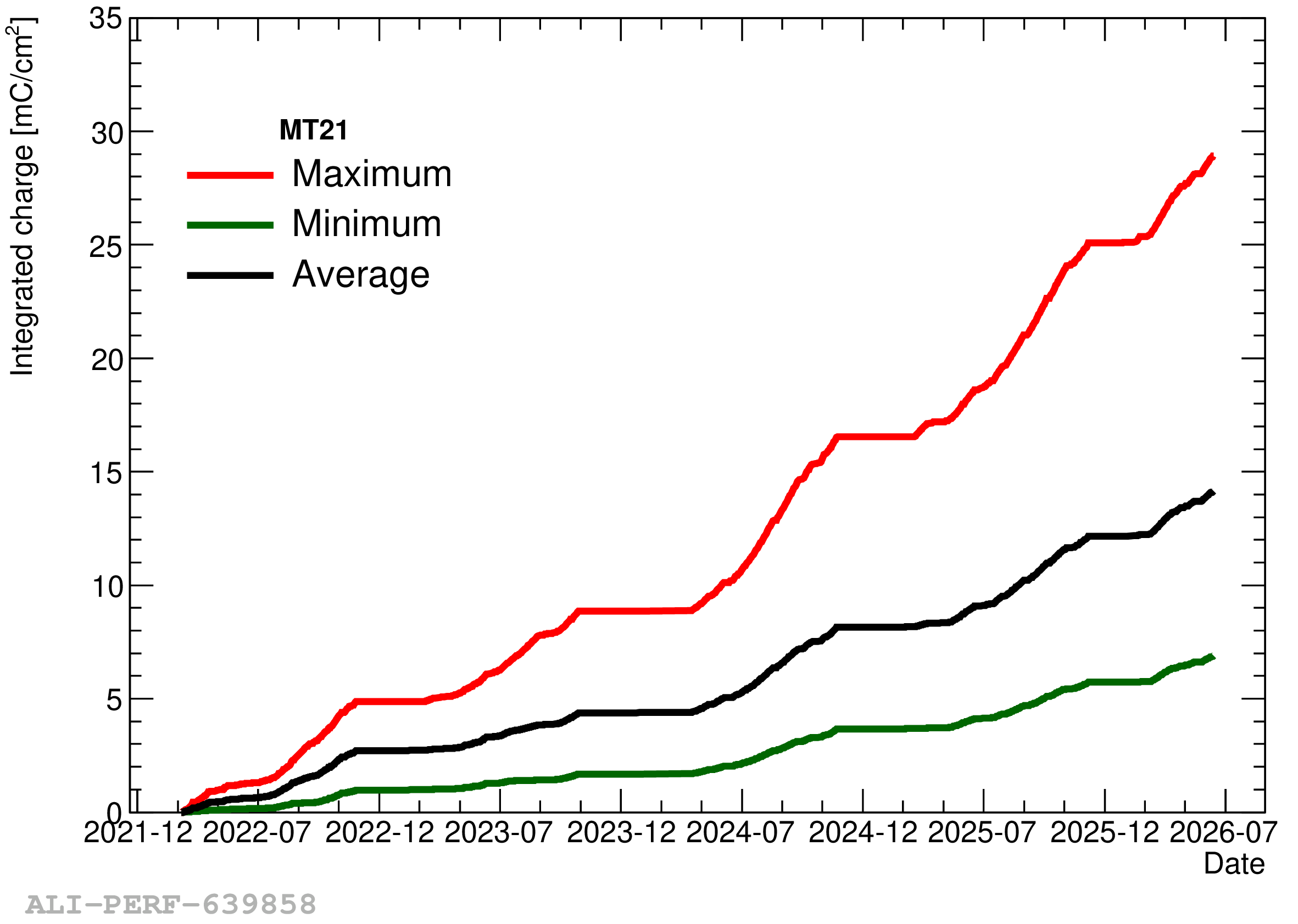}
    \caption{MT21 integrated charge.}
    \label{fig:intCharge_MT21}
  \end{subfigure}
  \begin{subfigure}[t]{.4\linewidth}
    \centering
    \includegraphics[width=\linewidth]{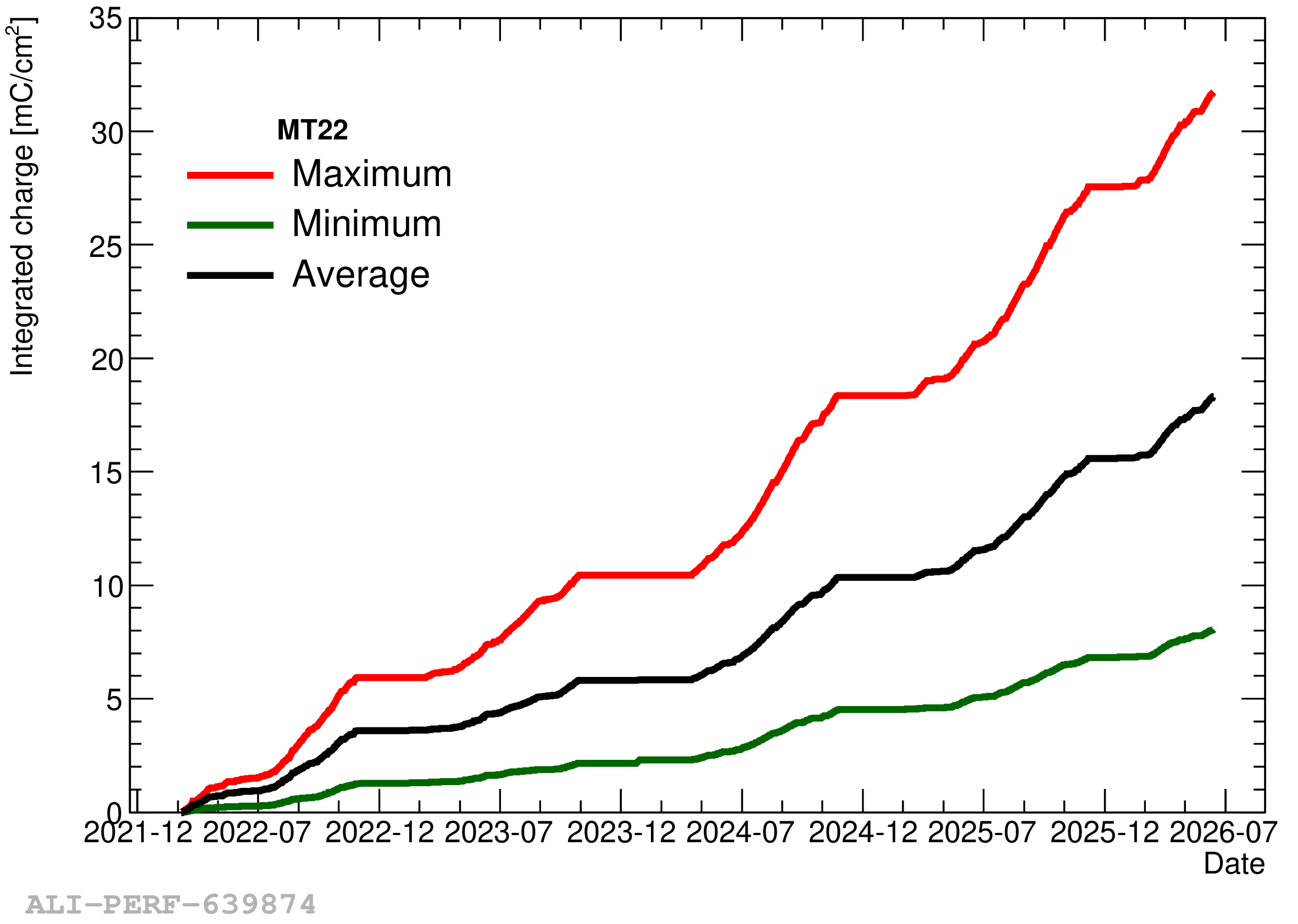}
    \caption{MT122 integrated charge.}
    \label{fig:intCharge_MT22}
  \end{subfigure}
  \caption{RPC integrated charge as a function of time during LHC Run 3. Black curve: plane average. Green (red) curve: RPC with the lowest (highest) integrated charge at the end of Run 3.}
  \label{fig:intCharge}
\end{figure}

The integrated charge is defined as the integral of the absorbed current as a function of time, which is used as a proxy to quantify the detector aging. \Cref{fig:intCharge_MT11,fig:intCharge_MT12,fig:intCharge_MT21,fig:intCharge_MT22} show the values of integrated charge for the four MID planes, with the same colour code as Fig, \ref{fig:darkCurrent}. The integrated charge has been computed without subtracting the RPC dark current since, for most of the RPCs, this is negligible with respect to the current absorbed with collisions. During the R\&D studies for the ALICE RPCs, an ageing campaign was conducted and the detectors were certified up to an integrated charge of 50~mC/cm$^{2}$ \cite{agingALICE}. 

If the integrated charge during Run 1 and Run 2 is summed to the values of Run 3, some of the RPCs are found to be close to the end of their certified lifetime. For the moment, no performance degradation has been observed in any of the detectors; nonetheless, a campaign of spare RPC production and testing is currently underway, to ensure the availability of spares, in case of potential replacement in the near future.

\section{Conclusions and outlook}
\label{sec:conc}

A comprehensive study of the ALICE MID RPCs performance throughout the LHC Run 3 has been carried out. The detectors have performed extremely well for the whole duration of the analysed period, leading to over 98\% availability and good data quality. Efficiency is stable across all detection planes and greater than 96\%. The average dark current is consistently lower than 0.0001~~$\mu \text{A}/\text{cm}^{2}$ and stable, and dark counting rate is below 1~Hz/cm$^{2}$ for all the RPCs. A single RPC on the MT22 plane is showing a significant increase in absorbed dark current, not accompanied by any loss of efficiency or increase in dark counting rate. While the behavior of this detector will be closely monitored, it does not pose any significant issue for the moment. 

Since a few RPCs are approaching the end of their certified lifetime (50~mC/cm$^{2}$), a campaign of production and testing of new RPCs is ongoing, to ensure the availability of a sufficient number of spare detectors to possibly replace the most aged RPCs before the start of LHC Run 4.


\newpage




\printcredits

\bibliographystyle{model1-num-names}

\bibliography{cas-refs}

\end{document}